# Internal thermal stratification of Leidenfrost droplets

Xun Zhu[1†], Ruina Xu[1†*], Haowei Lu[1], Gaoyuan Wang[1], Fanshuo Meng[1], Peixue Jiang[1*]

1 Department of Energy and Power Engineering, Key Laboratory for Thermal Science and Power Engineering of Ministry of Education, Tsinghua University, Beijing 100084, PR China

† These authors contributed equally.

* Corresponding author. Email: ruinaxu@mail.tsinghua.edu.cn; jiangpx@mail.tsinghua.edu.cn

## Abstract

The Leidenfrost effect, the levitation of a liquid droplet on its own vapor, is a quintessential phenomenon in phase-change physics. The associated heat transfer minimum (the Leidenfrost point (LFP)) has traditionally been attributed primarily to the thermal insulation of the vapor layer. Here, through simultaneous visualization of internal velocity and temperature fields, we discover a double-layer thermal stratification inside a Leidenfrost droplet. In a hot-bottom configuration, thermal accumulation at the droplet base creates an additional internal resistance that deepens the heat transfer minimum. Direct interfacial heat flux measurements show that this minimum coincides with the hot-bottom state, supporting the role of internal thermal resistance. As internal vortical transport overcomes thermal accumulation at the droplet base, the stratification inverts to a hot-top configuration, restoring convective transport and driving heat-transfer recovery beyond the minimum. Scaling laws for the vortex dynamics and temperature gradients further capture the observed behavior across droplet scales and fluid compositions. We further demonstrate that this minimum can be actively modulated through solutal Marangoni flows and gas-mediated vapor-flux enhancement. Our findings reveal that the Leidenfrost heat transfer minimum arises from a coupled transition between vapor layer insulation and internal fluid transport.

The Leidenfrost effect, the levitation of a liquid droplet above a superheated surface, is a classic phase-change phenomenon first described in 1756[1]. The vapor layer that sustains levitation simultaneously acts as a thermal barrier; its low conductivity severely impedes heat transfer and drives the system to a fundamental minimum: the Leidenfrost point (LFP)[2–5]. Since Nukiyama’s seminal boiling curve[2], theoretical accounts of this minimum and the subsequent recovery in heat flux have focused almost exclusively on the properties of the vapor layer itself: its thickness[6,7], stability[8–10], and the interfacial conditions[11–13] governing its dynamics. However, the spatiotemporally coupled thermofluid structure of the droplet represents a complementary degree of freedom that has remained elusive, leaving a fundamental gap in our physical picture of how the heat transfer minimum arises and is eventually surpassed.

The Leidenfrost minimum corresponds to a critical transition on the boiling curve that separates the regimes of contact and film boiling[2,3]. Physically, the mechanisms by which the minimum is reached and subsequently crossed remain a central open question. Technologically, the Leidenfrost effect acts as a double-edged sword: the abrupt collapse of heat transfer at the minimum poses a critical risk of temperature spikes in phase-change-based cooling systems[14–16], whereas the vapor-mediated transition from liquid–solid contact to vapor-cushioned levitation enables high-mobility droplet transport[17,18], drag reduction[19], self-propulsion[20–22], and green chemistry[23,24]. The ability to predict and manipulate this minimum therefore hinges on a complete understanding of the physics that governs it.

To date, strategies for controlling the Leidenfrost effect have been predominantly surface-centric, leveraging engineered structures to alter liquid–solid interfacial states[14,25–27]. These approaches have proven effective for heat transfer enhancement[28–30] and inhibition of the Leidenfrost state[14,31]. While recent efforts have also explored fluid-based modulation[32–36], the targeted regulation of the coupled thermofluid structure to manipulate the heat transfer minimum remains unexplored. Because the vapor layer is sustained by evaporation from the droplet, any change in the droplet’s internal convective state inevitably affects the vapor dynamics and, consequently, the onset and depth of the heat transfer minimum. However, exploring this internal degree of freedom has been hindered by the inability to simultaneously resolve the internal velocity, temperature, and vapor layer dynamics of a levitating droplet.

In this study, by simultaneously resolving the internal velocity field, temperature field, and bottom view vapor layer dynamics, we reveal a double-layer thermal stratification that exhibits two distinct configurations: a hot-bottom state and a hot-top state. Driven by competition between intrinsic transport timescales, the transition between these states coincides with the droplet’s traversal of the heat transfer minimum. The hot-bottom state induces an additional, self-induced internal thermal resistance that, coupled with the insulating vapor layer, fundamentally deepens the heat transfer minimum. We formulate an internal thermal resistance model and a scaling law for vapor-layer-mediated internal vortex convection, confirming the generality of this phenomenon across droplet scales and fluid properties. Finally, we demonstrate active modulation of the heat transfer minimum via solutal Marangoni flows and gas-mediated vapor flux enhancement.

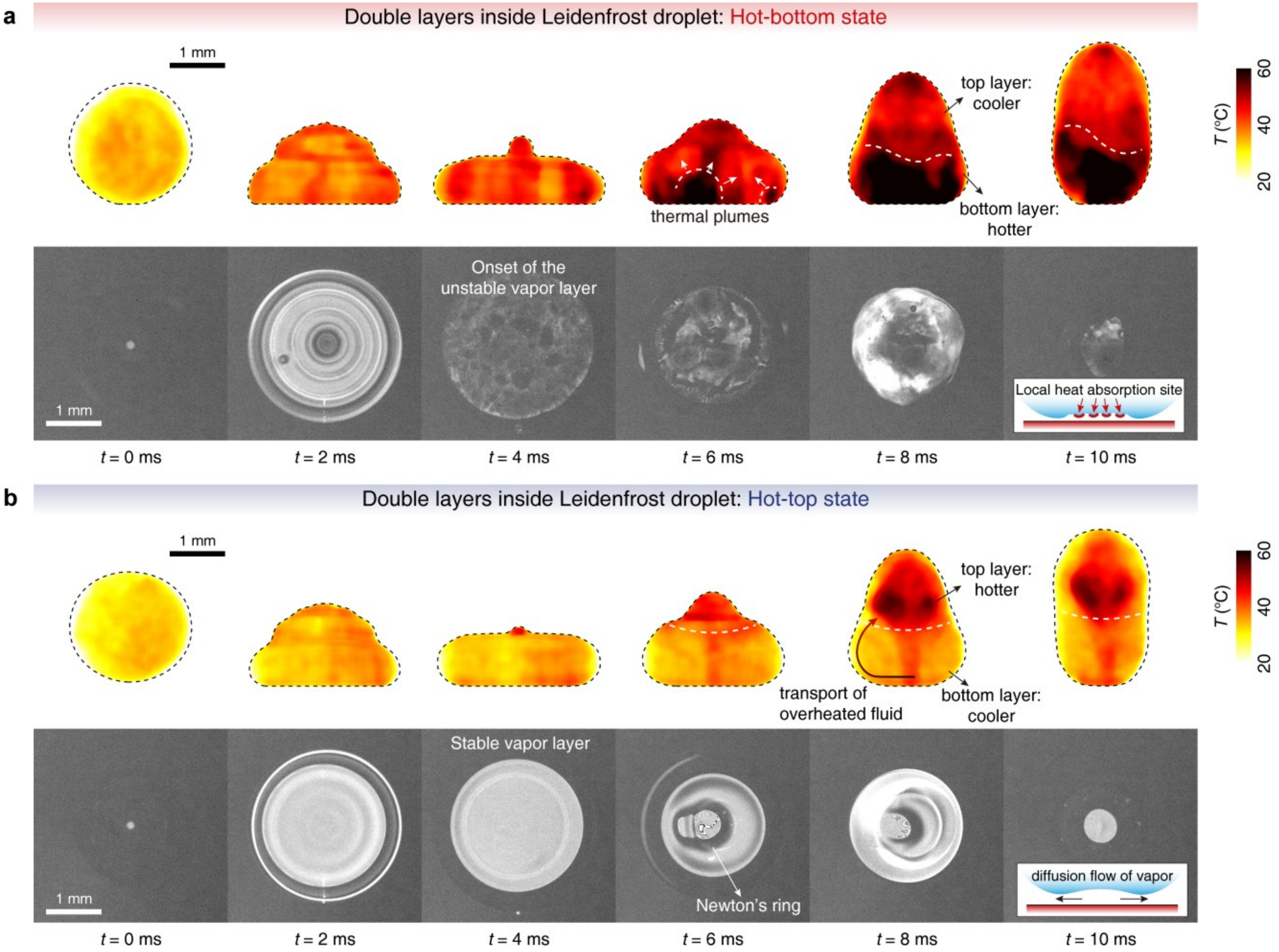

**Fig. 1 | Internal thermal stratification of Leidenfrost droplets. a,** The temperature fields and bottom view snapshots of a Leidenfrost droplet with an unstable vapor layer. The liquid used here is water. The snapshots show a droplet with an initial diameter $D_0$ = 2.23 mm and an impact velocity $U_0$ = 0.34 m/s impacting a surface at a temperature $T_w$ = 450 °C. Side view 2c-PLIF measurements show the bulk liquid temperature distribution within the droplet. The fluctuating liquid–vapor interface results in several local heat absorption sites. Plume-like thermal structures are formed at the bottom of the droplet and maintain a temperature difference higher than that of the top layer. The white dashed lines and arrows indicate the boundary and diffusion direction of the hot fluid, respectively. **b,** The temperature fields and bottom view snapshots of Leidenfrost droplets with a stable vapor layer (fluid: water, $D_0$ = 2.23 mm, $U_0$ = 0.34 m/s, and $T_w$ = 590 °C). Internal vortices could be observed in the flow structure, which drive the transport of the superheated fluid from the thermal boundary layer (TBL) to the top layer of the droplet, as indicated by the arrows.

## Double-layer thermal stratification inside Leidenfrost droplets

In our experiments, a droplet of initial diameter $D_0$ and impact velocity $U_0$ is released onto a heated surface at temperature $T_w$. The Leidenfrost effect occurs when $T_w$ exceeds the dynamic LFP $T_{DL}$, defined as the temperature above which the impacting droplet no longer makes direct contact with the surface[4,5], as confirmed by bottom view imaging. Our experimental platform integrates microparticle image velocimetry (μPIV), two-color planar laser-induced fluorescence (2c-PLIF), and single-wavelength reflection interference (RI) principles[37,38], enabling the simultaneous acquisition of the internal velocity field, internal temperature field, and bottom view vapor layer morphology (**Extended Data Fig. 1, Supplementary Video 1**; see **Methods** for details). The internal structure of the Leidenfrost droplet exhibits spontaneous double-layer stratification (**Fig. 1b, Extended Data Fig. 2, Supplementary Video 2**). The liquid separates into a hotter bottom layer and a cooler top layer, with a sustained temperature difference of 10–20 °C. Concurrent bottom view imaging reveals an unstable vapor layer that fluctuates from an initial perturbation (**Supplementary Fig. 1**). The fluctuating liquid–vapor interface creates spatially localized sites of reduced vapor layer thickness. The liquid adjacent to these sites absorbs a higher heat flux, and the resulting hot fluid is advected upward by the droplet’s recoiling flow, forming a continuous hot layer at the bottom of the droplet.

Upon further increasing $T_w$, we discovered that the higher-temperature liquid layer shifted to the top of the droplet (**Fig. 1b, Extended Data Fig. 3 and Supplementary Video 3**). Within this regime, a stable vapor layer forms beneath the Leidenfrost droplet, which enables continuous vapor drainage by diffusion. Governed by the viscous stress balance, the liquid within the droplet near the liquid–vapor interface follows the same flow direction as the vapor flow. The overheated fluid within the thermal boundary layer (TBL) from the droplet bottom is transported to the droplet top layer, maintaining the temperature difference between the two layers. This observation extends our understanding of vapor-driven internal circulation[17,32] to the dynamic impact and rebound regime, where the resulting internal vortical circulation sustains hot-top thermal stratification. Notably, the double-layer thermal structure persists over successive rebounds and remains evident even after multiple impacts (**Extended Data Fig. 4**).

The evaporation and boiling dynamics of droplets are strongly correlated with $T_w$ and are conventionally categorized into four regimes (evaporation, nucleate boiling, contact boiling, and film boiling, i.e., the Leidenfrost effect; **Supplementary Fig. 2** and **Supplementary Video 4** illustrate a typical contact boiling phenomenon) according to previous morphological studies[5,6,8]. For a quasi-steady heat transfer process, such as pool boiling[2,16,28] or spray cooling[15,29], the Leidenfrost effect occurs when the temperature exceeds the LFP, indicating a sharp transition in heat transfer mechanisms. However, our findings indicate that during the transient process of droplet impingement, the Leidenfrost regime itself is further subdivided into hot-bottom and hot-top states (**Fig. 2c**). The thermal stratification inversion of these double layers reveals a previously unrecognized transition point internal to the film boiling regime.

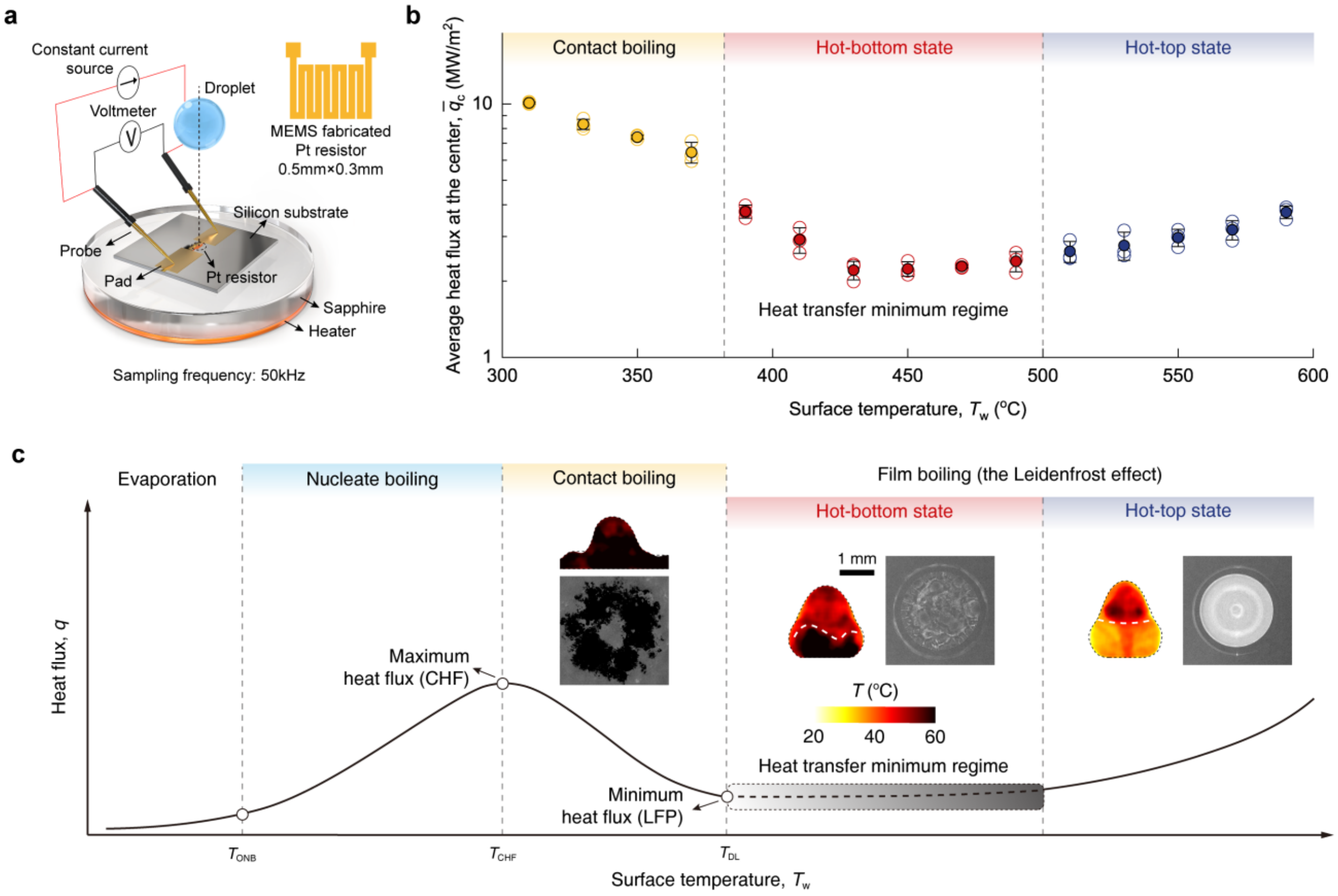

**Fig. 2 | Direct heat flux measurements identify the hot-bottom state as the heat transfer minimum.** **a,** Schematic of the interface heat flux measurements. **b,** Measured average interface heat flux within the impact time window (12.5 ms) $\bar{q}_c$ as a function of surface temperature $T_w$ (fluid: water, $D_0 = 2.23$ mm, and $U_0 = 0.46$ m/s), showing that the hot-bottom regime constitutes the heat transfer minimum region. **c,** The droplet dynamics at different $T_w$ can be categorized into evaporation, nucleate boiling, contact boiling, and film boiling (i.e., the Leidenfrost effect) regimes. The hot-bottom state represents a new transition regime between contact boiling and film boiling regimes. The LFP is defined as the lower bound of the hot-bottom state. Typical internal temperature fields and bottom view imaging snapshots are shown as insets.

A natural question then follows: does this internal transition point coincide with the heat transfer minimum? To address this question, we measure the surface heat flux at the droplet impact point. A thin-film platinum resistor, microfabricated directly beneath the impact location, measures the transient surface temperature (**Fig. 2a**), which is converted to the local heat flux by an inverse heat conduction analysis (**Methods; Supplementary Note 6; Supplementary Figs. 3–8**). The surface heat flux averaged over the droplet impact window (12.5 ms) is plotted against $T_w$ in **Fig. 2b**, revealing that the Leidenfrost heat transfer minimum occurs in the hot-bottom regime, whereas the hot-top regime coincides with the recovery of heat flux beyond the minimum. Having located the heat transfer minimum regime in the hot-bottom state, we next examine why this state suppresses heat transfer.

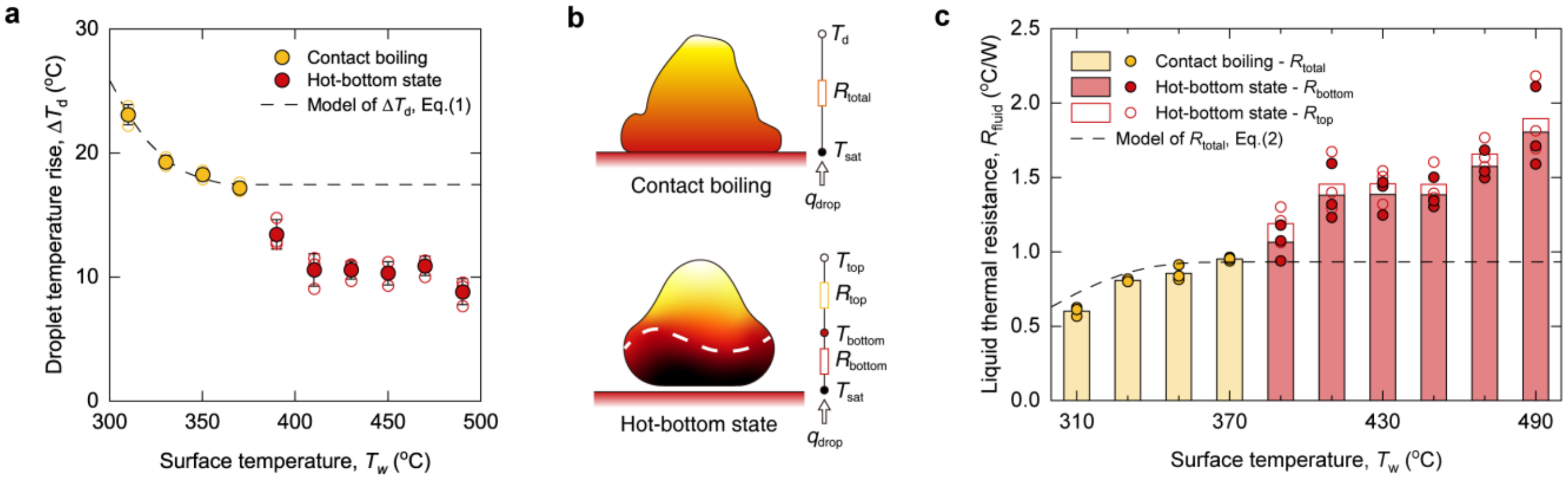

**Fig. 3 | Internal thermal resistance deepens the Leidenfrost minimum.** **a,** Droplet temperature rise $\Delta T_d = T_d - T_{d,0}$ as a function of surface temperature $T_w$ (fluid: water, $D_0$ = 2.23 mm, and $U_0$ = 0.46 m/s). $\Delta T_d$ is the difference between the spatially averaged droplet temperature $T_d$ at $t = 0.85\tau_{drop}$ and the initial droplet temperature $T_{d,0}$. The black dashed line denotes the prediction model of droplet temperature rise, **Eq. (1)**. The error bars represent the standard deviation of repeated experiments. **b,** Schematic of the droplet temperature profile and thermal resistance path for droplets in contact boiling and hot-bottom states. The white dashed line shows the distinct boundary of the liquid layer stratification. **c,** Plot of different liquid thermal resistances against surface temperature $T_w$. The black dashed line denotes the theoretical trend of total thermal resistance $R_{total}$, **Eq. (2)**.

## Internal thermal resistance

Conventionally, the onset of the Leidenfrost effect is attributed to the formation of a vapor layer[4], whose thermal resistance severely impedes heat absorption (**Supplementary Fig. 9**). The formation dynamics of the vapor layer can be characterized by a scaling relationship between the contact boiling area and surface temperature $\bar{A}_c \sim (T_w - T_{DL})^3$ (**Supplementary Fig. 10**). By modeling the heat flux contributions from wetted areas and dry patches (see **Supplementary Note 2** for a detailed derivation), the increase in droplet temperature can be expressed as follows:

$$\Delta T_d \sim \begin{cases} C \cdot (T_w - T_{DL})^3 + \Delta T_{d,Leid}, & T_w < T_{DL} \\ \Delta T_{d,Leid}, & T_w \geq T_{DL} \end{cases} \tag{1}$$

which indicates that as the wetted area vanishes at the onset of the Leidenfrost effect, the increase in droplet temperature should approach $\Delta T_{d,Leid} \sim 17.5\ ^\circ\mathrm{C}$ (**Fig. 2a** for droplets with $D_0$ = 2.23 mm and $U_0$ = 0.46 m/s; see **Supplementary Fig. 11a–b** for droplets with other parameters).

However, beyond the contribution of the vapor layer, a systematic discrepancy of approximately 38% persists between the measured droplet temperature rise and the model prediction (**Fig. 3a**). This unaccounted deficit raises a fundamental question: does the droplet’s internal transport structure constitute an additional mechanism governing the heat transfer minimum?

To address this, we formulate an internal liquid thermal resistance model. Inspired by the classical thermal resistance model, which describes the relationship between heat flux and temperature difference, we model the heat transfer pathway through the stratified liquid. Because of the vigorous contact-induced mixing, contact boiling droplets are thermally well mixed. Therefore, we consider contact boiling droplets as single-layer structures with bulk and liquid–vapor interface temperatures denoted as $T_{\text{d}}$ and $T_{\text{sat}}$, respectively (**Fig. 3b**). The total liquid thermal resistance, $R_{\text{total}}$, is defined through the droplet absorption heat flux $q_{\text{drop}}$, and **Eq. (1)**:

$$R_{\text{total}} = \frac{(T_{sat} - T_{d,0}) - \Delta T_d}{\Delta T_d} \cdot \frac{\Delta t}{m c_{p,l}} \tag{2}$$

where $T_{\text{d,0}}$ is the initial droplet temperature, $m$ is the droplet mass, $c_{\text{p,l}}$ is the specific heat of the liquid, and $\Delta t$ is the time since droplet impact.

Owing to the distinct thermal stratification of the hot-bottom Leidenfrost droplets, the thermal resistances of the bottom and top liquid layers are evaluated using the mean fluid temperature of each domain: $R_{bottom} = (T_{sat} - T_{bottom})/q_{drop}$ and $R_{top} = (T_{bottom} - T_{top})/q_{drop}$ (**Fig. 3b**). However, we find that the thermal resistance of the bottom liquid layer alone already exceeds the theoretical prediction for the entire fluid domain (**Fig. 3c, Supplementary Fig. 11c–d**).

The physical implication is clear: because heated fluid is inefficiently transported away from the liquid–vapor interface and instead accumulates at the droplet bottom, the thermal stratification compresses the temperature gradient between the interface and the bulk, thereby suppressing heat absorption. Consistent with this mechanism, transient surface heat flux measurements reveal a sudden decrease in the heat flux once the bottom hot fluid layer has formed, further confirming the shielding effect of the internal thermal resistance on droplet heat absorption (**Extended Data Fig. 5**). For larger droplets ($D_0$ = 3.8 mm), the hot-bottom layer persists and is geometrically thinner than the droplet diameter but occupies a substantially larger absolute volume of thermally blocked fluid (**Supplementary Fig. 12**). This finding indicates that the heat transfer efficiency in the Leidenfrost regime can be maximized by shrinking the droplet toward the micrometer scale, which aligns with the fluid minimization strategies in spray cooling[15,29] and thin film evaporation[39,40]. We identify this self-induced thermal resistance as a previously unrecognized contribution to the origin of the LFP, wherein the droplet’s internal stratification deepens the heat transfer minimum beyond what the vapor layer alone would produce.

## The inversion of double layers

The recovery of heat transfer beyond the minimum is realized by the inversion of the double layers, in which internal vortices resume convective heat transport and carry the droplet into the hot-top state. While surface radiation is conventionally invoked to explain the increase in heat flux beyond the LFP, its contribution remains relatively small at moderate wall temperatures ($T_w$ = 500–600°C), where the heat flux minimum is first crossed. The observed recovery of heat absorption therefore points to a change in the fluid’s intrinsic convective transport as the underlying mechanism. Specifically, propelled by the vapor-shear-driven vortex advection (**Fig. 4a–b**), the internal vortices within the double-layer structure transport superheated fluid from the droplet’s base to the top, thereby enhancing the overall heat uptake. Transient interface heat flux measurements corroborate this mechanism: the heat flux increases at the moment the internal vortices form (**Extended Data Fig. 6**).

The spatial inversion of the double layers can be understood through competition among intrinsic transport timescales (**Fig. 4c–d, Extended Data Table 1**). Upon approaching the heated surface, a TBL forms at the liquid–vapor interface on a timescale $\tau_{\mathrm{TBL}} \sim O$ (10 μs) (see **Supplementary Note 1**), which is orders of magnitude shorter than all other dynamic processes. The TBL may therefore be regarded as instantaneously established.

In the hot-bottom state, the timescale of droplet impact $\tau_{\mathrm{drop}} \sim O$ (10 ms) (**Extended Data Fig. 4a**) is comparable to the advection timescale $\tau_{\mathrm{adv}} \sim 5$ ms, which drives the transport of hot fluid from the TBL into the bulk of the droplet. After localized plume-like thermal structures form ($t = 3$ ms, corresponding to the onset of vapor layer instability), this hot fluid is advected into the bottom layer before the droplet rebounds.

In the hot-top state, however, the vapor layer is stable, and the viscous coupling described above generates internal vortices with a characteristic timescale $\tau_{\mathrm{vort}} \sim O$ (1 ms), an order of magnitude shorter than $\tau_{\mathrm{adv}}$ and $\tau_{\mathrm{drop}}$. Consequently, the heated liquid within the TBL is swept directly to the top by vortical circulation, preempting slower recoil-induced advection that would otherwise accumulate hot fluid in the droplet’s base. The double-layer structure thus inverts from the hot-bottom state to the hot-top state (**Fig. 4d**).

In addition to surface temperature $T_w$, droplet impact velocity $U_0$ is another critical parameter that governs Leidenfrost dynamics[8,41]. Their effects are captured by two dimensionless numbers, namely, the evaporation number, $Ev = \mu_v k_v \Delta T / \sigma \rho_v L D_0$, which is used to quantify the vapor generation strength, and the Weber number, $We = \rho_l D_0 U_0^2 / \sigma$, which is used to quantify the impact inertia. The phase diagram of droplet behaviors in terms of $Ev$ and $We$ is shown in **Fig. 4e**, where both the external morphologies and internal dynamics are mapped. Four distinct regimes are identified: contact boiling, the hot-bottom state, the hot-top state, and a hybrid phenomenon regime. Over the range $We \approx 2 - 10$, both the hot-bottom and hot-top states are robustly observed. Generally, increasing $Ev$ or decreasing $We$ stabilizes the vapor layer, driving the transition from contact boiling through the hot-bottom state and finally the hot-top state.

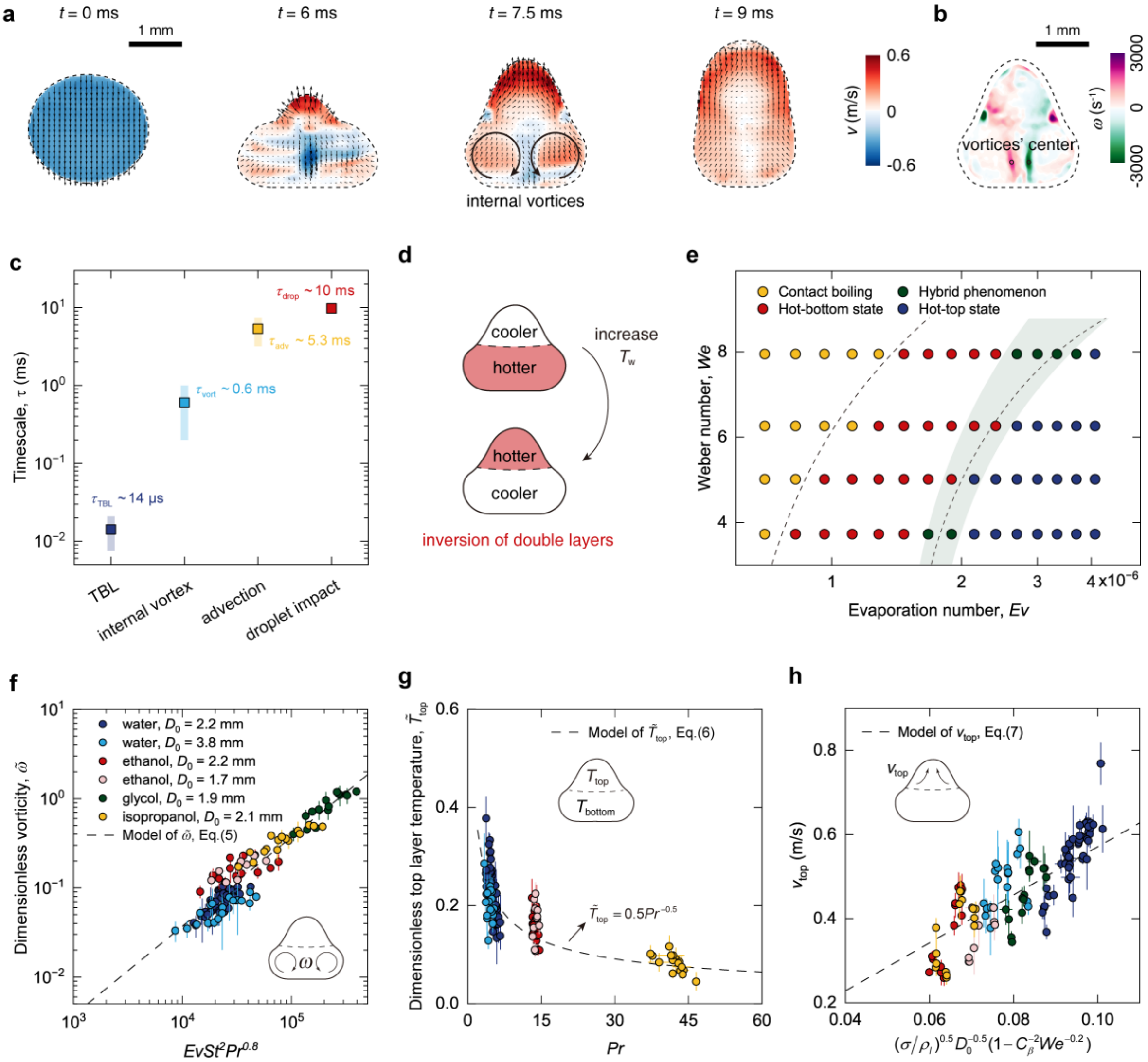

**Fig. 4 | Flow inversion of double layers governed by the competition of timescales and scaling laws.** **a,** Velocity fields of a Leidenfrost droplet with a stable vapor layer (fluid: water, $D_0$ = 2.23 mm, $U_0$ = 0.34 m/s, and $T_w$ = 590 °C). Internal vortices are visible in the flow structure, which drive the transport of superheated fluid from the thermal boundary layer (TBL) to the top layer of the droplet, as indicated by the arrows. **b**, Vorticity field of a Leidenfrost droplet under the same parameters as in **a**. **c,** Timescales governing the distinct double-layer phenomena for water droplets ($D_0$ = 2.23 mm). Shaded regions represent the range of timescales across the parameter space. Squares denote their averages. **d,** Schematic of the bottom-to-top inversion of the internal hot fluid layer with increasing surface temperature. **e,** Phase diagram summarizing different phenomena for water droplets ($D_0$ = 2.23 mm) over a range of surface temperatures $T_w$ and droplet impact velocities $U_0$. The black dashed lines mark the boundaries separating contact boiling from the two double-layer phenomena. The green shaded region denotes the possible regime of the hybrid phenomenon. **f,** Scaling law of the dimensionless vorticity $\tilde{\omega}$ (**Eq. 5**, black dashed line) across different fluids (water, ethanol, glycol, and isopropanol). **g,** Dimensionless top-layer temperature $\tilde{T}_{top}$ as a function of $Pr$ across different fluids. The results agree well with a constant pre-factor of 0.5. **h,** Vertical flow velocity $v_{top}$ of the droplet top layer (hot-top state) plotted against the right-hand side of **Eq. 7** (black dashed line) across different fluids. Schematics of the internal vortices, top layer temperature, and upward flow within the droplet are shown in the insets of **f–h**.

The hybrid phenomenon emerges at the boundary between the hot-bottom and hot-top states. Under specific combinations of $Ev$ and $We$, the onset of vapor layer instability occurs immediately before the droplet's detachment (**Supplementary Fig. 14, Supplementary Video 5**), producing a transient triple-layer stratification: the bulk fluid displays a characteristic hot-top profile, while a localized thermal plume briefly appears at the base just prior to rebound.

We derive a scaling law for the internal vortex dynamics. The vapor drainage flow is modeled by balancing the evaporation mass flux with the heat flux from the surface[4]: $k_v \Delta T/h \sim L\dot{M} = \rho_v \pi D_0 h u_v L$, where $h$ is the average vapor layer thickness, $u_v$ is the average vapor flow velocity, $\Delta T = T_w - T_{sat}$, and the physical properties are defined in **Supplementary Table 1**. The vapor layer thickness follows from the lubrication approximation[7]: $h \sim D_0(\mu_v/\rho_l D_0 U_0)^{2/3}$. The internal vortex flow is characterized by the vorticity $\omega = \nabla \times \vec{u} \sim u_d/D_0$, where $u_d$ is the characteristic liquid velocity at the interface. The coupling between the external vapor flow and the internal vortices is captured by a viscous stress balance across the liquid–vapor interface: $\mu_l u_d/D_0 \sim \mu_v u_v/h$. Combining these relationships yields the following (see **Supplementary Note 3**):

$$\tilde{\omega} = \frac{\mu_l \omega D_0}{\sigma} \sim Ev \cdot St^2 \tag{3}$$

where $\tilde{\omega}$ is the dimensionless vorticity and $St = \rho_l D_0 U_0/\mu_v$ is the Stokes number. In terms of the impact velocity, this reduces to the following scaling law:

$$\omega \sim U_0^2 \tag{4}$$

Experimental measurements across a range of $U_0$ confirm this quadratic scaling (**Extended Data Fig. 7**). The measured vorticity $\omega$ is defined as the average of the maximum absolute vorticity within each vortex of the counter-rotating pair.

We next investigate the influence of fluid properties, volatility, and droplet size on the double-layer flow structures in hot-top droplets. To refine the model, we incorporate the effect of viscous dissipation during vortex evolution (**Supplementary Figs. 15–18, Supplementary Note 3**). Incorporating viscous dissipation via the Prandtl number $Pr$ yields the following modified scaling:

$$\tilde{\omega} = \mu_l \omega D_0/\sigma \sim Ev \cdot St^2 \cdot Pr^{0.8} \tag{5}$$

with a pre-factor $C_\omega = 3.0766 \times 10^{-6}$. $\tilde{\omega}$ is defined as the dimensionless internal vorticity. **Eq. (5)** collapses data from water, ethanol, ethylene glycol, isopropanol, and different droplet sizes onto a single curve (**Fig. 4f**).

We next examine the coupled flow–heat transfer structure driven by internal vortices. We assume that the superheated liquid within the TBL at the liquid–vapor interface is entrained by the internal vortices and mixed into the flow boundary layer. This mixture is then transported to the droplet’s top layer, establishing inverted stratification. The top-layer temperature is thus approximated as the mixed temperature of fluid from the two boundary layers: $\delta T_{top} \sim (\delta - \delta_t)T_{d,0} + \delta_t T_{sat}$, where $\delta$ and $\delta_t$ are the thicknesses of the flow and TBLs, respectively. Using the standard scaling relations[42,43] $\delta \sim (\nu_l t)^{1/2}$ and $\delta_t \sim (\alpha_l t)^{1/2}$, the dimensionless top-layer temperature $\tilde{T}_{top} = (T_{top} - T_{d,0})/(T_{sat} - T_{d,0})$ becomes

$$\tilde{T}_{top} \sim \sqrt{\frac{\alpha_l}{\nu_l}} = Pr^{-\frac{1}{2}} \tag{6}$$

Our results reveal that $\tilde{T}_{top}$ depends only on the Prandtl number $Pr = \nu_l/\alpha_l$ and remains constant across the investigated parameter space regardless of variations in $U_0$ or $T_w$ (**Fig. 4g**). To validate the relationship in **Eq. (6)**, we tested several working fluids (water, ethanol, and isopropanol) and extended the $Pr$ range to approximately one order of magnitude ($Pr \approx 4 - 40$). Across this range, the measured $\tilde{T}_{top}$ collapses onto the predicted trend with a pre-factor of 0.5 (**Fig. 4g, Supplementary Fig. 8a**).

In contrast, the bottom layer displays a divergent thermal response: its average temperature increases monotonically with increasing $U_0$ (**Extended Data Fig. 8b**). This behavior originates from the strengthening of internal vortices at higher impact velocities, which widens the gap between vortices and accelerates the downward return flow. This descending flow actively transports high-temperature fluid from the top layer back to the droplet base. Observations confirm that the downward-flow region along the droplet centerline coincides with the high-temperature region in the bottom layer (**Extended Data Fig. 9, Supplementary Video 6**), corroborating this transport mechanism.

Furthermore, we develop a model for the upward flow in the droplet’s top layer, which is shaped by the morphological evolution of the receding droplet. After the maximum spread is reached, the Leidenfrost droplets retract under surface tension, and the top layer moves upward, driven by the rebound dynamics. Accounting for both the maximum spreading factor $\beta = D_m/D_0$ and the evolution of the droplet geometry (see **Supplementary Note 4**), the vertical flow velocity in the top layer is as follows:

$$v_{top} \sim \left(\frac{\sigma}{\rho_l}\right)^{0.5} D_0^{-0.5}\left(1 - C_\beta^{-2} We^{-0.2}\right) \tag{7}$$

where $C_\beta$ is the fitting pre-factor in the form of the scaling law $\beta = C_\beta We^{0.1}$ (**Supplementary Fig. 19**). **Eq. (7)** is in good agreement with the experimental results (**Fig. 4h**).

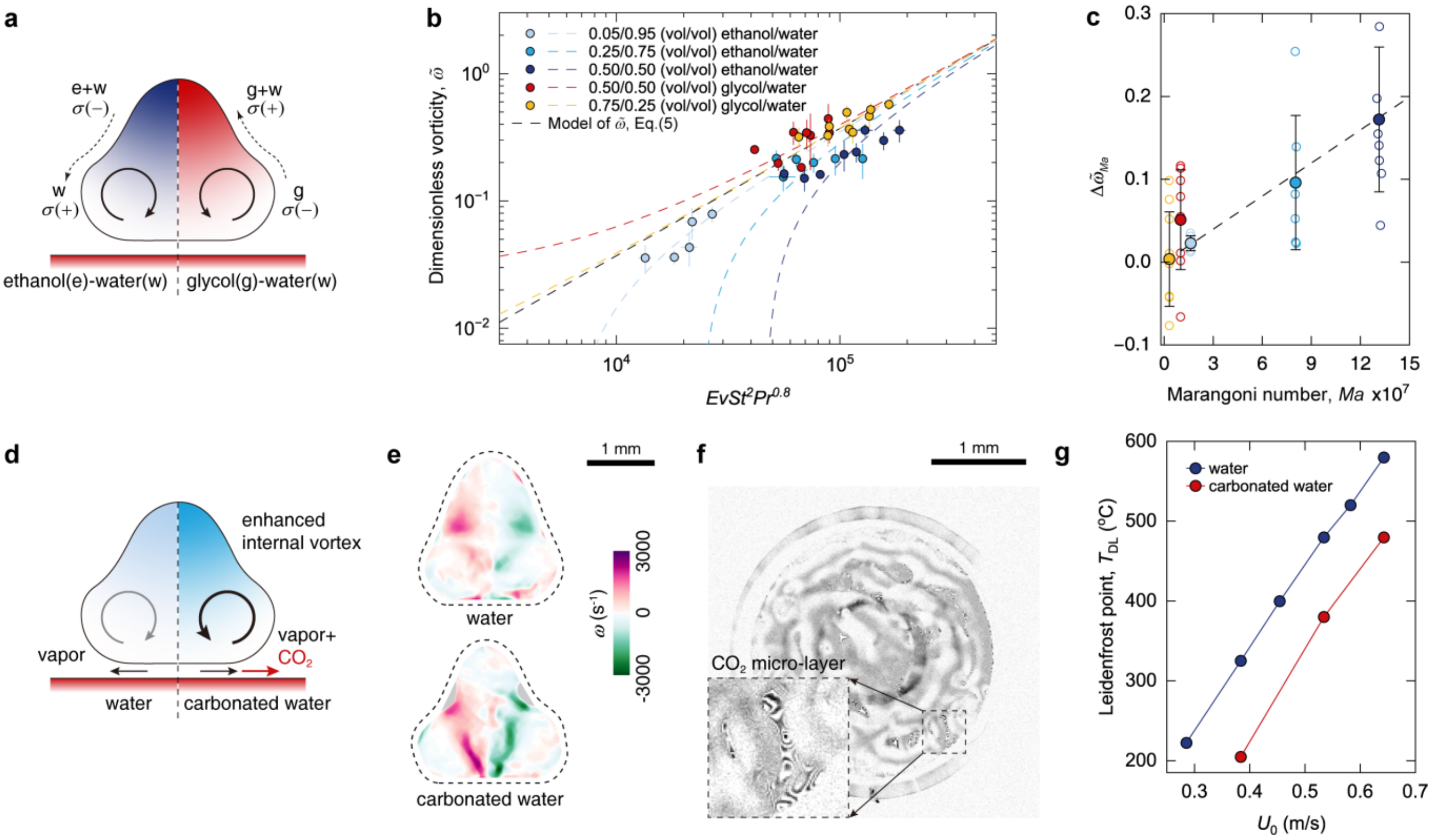

**Fig. 5 | Active modulation of internal transport structures. a,** Schematic of Marangoni flow impacting the internal circulation of two types of binary mixtures: ethanol–water and glycol–water. b, Decrease or increase in dimensionless vorticity $\tilde{\omega}_{mix}$ modulated by Marangoni stress (**Eq. (8)**) across different compositions of binary mixtures. **c,** Plot of the difference in dimensionless vorticity induced by the Marangoni stress $\Delta\tilde{\omega}_{Ma}$ against the Marangoni number $Ma$. The dashed line indicates a linear relationship. **d,** Schematic of the additional $CO_2$ layer beneath the Leidenfrost droplet and its enhancement of the internal vortex. **e,** Vorticity fields of water and carbonated water Leidenfrost droplets with $D_0$ = 2.23 mm, $U_0$ = 0.36 m/s, and $T_w$ = 500 ℃. **f,** Bottom view of carbonated water droplets with the same impact parameters as **e**. **g,** Plot of the Leidenfrost point $T_{DL}$ against $U_0$ for water and carbonated water droplets.

## Manipulating the heat transfer minimum via double layers

Guided by our understanding of the double-layer mechanism within Leidenfrost droplets, we demonstrate precise manipulation of these structures. In binary fluid mixtures, evaporation-induced compositional gradients generate solutal Marangoni stresses[36,44,45] that either reinforce or oppose internal vortices (**Fig. 5a**).

In ethanol–water mixtures, the preferential evaporation of ethanol enriches the droplet base with water, increasing the local surface tension and inducing a Marangoni flow that opposes the vortices, suppressing their intensity. Conversely, in glycol–water mixtures, the base becomes enriched with less volatile glycol, lowering the local surface tension and generating a codirectional Marangoni flow that strengthens the vortices. These opposing effects are captured by modified vorticity scaling:

$$\tilde{\omega}_{mix} \sim Ev \cdot St^2 \cdot Pr^{0.8} \pm \Delta\tilde{\omega}_{Ma} \tag{8}$$

where $\Delta\tilde{\omega}_{Ma}$ is the dimensionless vorticity shift induced by Marangoni stress. The dimensionless numbers $Ev$, $St$, and $Pr$ are calculated using the mixture properties at the relevant composition (**Supplementary**

**Table 1, Supplementary Note 5**). The predicted suppression and enhancement of vorticity for ethanol–water and glycol–water mixtures, respectively, are confirmed experimentally (**Fig. 5b**).

To quantify the Marangoni contribution, we balance the solutal Marangoni stress against viscous and diffusive transport. The Marangoni number $Ma = \Delta\sigma D_0/\mu_l D$ characterizes the strength of the composition-driven flow[44], where $D$ is the diffusion coefficient and $\Delta\sigma$ is the difference in surface tension between the mixture and the less volatile component (**Supplementary Fig. 20**). For both binary mixtures, the discrepancy between the measured vorticity and single-component scaling laws (**Eqs. 5 and 8**) scales linearly with $Ma$ (**Fig. 5c**). These results demonstrate that Marangoni stresses modulate internal circulation, thereby facilitating the crossing of the heat transfer minimum.

As a second, independent approach, we employ carbonated water to increase the vapor flux beneath the droplet via $CO_2$ degassing[46,47] (**Fig. 5d**). Compared with pure water, carbonated water Leidenfrost droplets exhibit higher internal vorticity (**Fig. 5e, Supplementary Fig. 21**). This increase is driven by $CO_2$ degassing, which generates localized microlayers and increases the total gas flux within the vapor layer (**Fig. 5f, Supplementary Fig. 22, Supplementary Video 7**), thereby strengthening the viscous coupling that drives the internal vortices. This gas-mediated intensification of the internal circulation lowers the dynamic LFP $T_{DL}$ by approximately 100 ℃ (**Fig. 5g, Supplementary Figs. 23–24**). Mechanistically, the enhanced vapor flux advances both the stabilization of the vapor layer and the formation of internal vortices, accelerating both the approach to and the crossing of the heat transfer minimum. These results demonstrate that the internal transport state of the fluid constitutes an independent and tunable control parameter of the LFP.

## Conclusions and outlook

We have identified and characterized the double-layer phenomenon within Leidenfrost droplets, a distinct internal thermal stratification governed by the competition between advection-driven hot fluid transport and vapor-shear-driven vortex advection. Spatial inversion from a hot-bottom to a hot-top double layer emerges as the defining physical event of the heat transfer minimum, representing a transition encoded not only in the vapor layer but also in the internal transport structure of the droplet. Direct measurements of the interface heat flux confirm this picture, locating the minimum within the hot-bottom state and showing its recovery as the internal vortices resume convective transport. Through active modulation of internal transport, we effectively reduce the dependence on extreme superheating temperatures and engineered surface structures to manipulate the Leidenfrost effect. From a broader perspective, the discovery of these previously unrecognized double-layer dynamics highlights the necessity of re-evaluating the fundamental transport couplings within fluids in phase-change processes, especially under conditions of micro-/nanoconfinement[16,48,49], complex rheology[32,50], or external fields[34,35]. Unlocking these inherent mechanisms will not only open new technological avenues but also provide profound theoretical insights into the coupled thermofluid dynamics underlying extreme heat and mass transfer.

# Methods

## Measurements of the droplet internal velocity and temperature field

The experimental method combine μPIV and two-color 2c-PLIF to measure the internal velocity and temperature field inside the droplets, respectively. A dual-pulse Nd:YAG laser (Litron LD25-527) operating at 527 nm was used to illuminate the fluorescent tracers. Three fluorescent tracers were added to the test liquid, including 1 wt% polystyrene microspheres as the μPIV tracer and two types of LIF dyes (fluorescein sodium, FL, and sulforhodamine 101, SR), with different temperature sensitivities for 2c-PLIF measurements. For each test fluid, we selected different concentrations of LIF dyes to produce a suitable fluorescence signal intensity for the measurements ($C_{\mathrm{FL}} = 7 \times 10^{-5}$ mol/L and $C_{\mathrm{SR}} = 1.4 \times 10^{-6}$ mol/L for water, $C_{\mathrm{FL}} = 4.2 \times 10^{-5}$ mol/L and $C_{\mathrm{SR}} = 1.5 \times 10^{-6}$ mol/L for ethanol, and $C_{\mathrm{FL}} = 2.1 \times 10^{-5}$ mol/L and $C_{\mathrm{SR}} = 5.8 \times 10^{-6}$ mol/L for isopropanol). The induced fluorescence signals were captured by a microscopic lens (Questar QM100) and filtered by a combination of optical filers, and the fluorescence pictures of each LIF dye were separately recorded by two synchronized high-speed cameras (Photron Mini AX100, Photron SA-Z). The measurements were acquired at 4000 fps, with a spatial resolution was 3.259 μm/pixel.

The raw images were postprocessed to finally obtain the velocity and temperature fields within the droplets. The main principle of 2c-PLIF is ratiometric measurement, which eliminates the nonuniformity of the laser intensity as well as the reflection and refraction at the phase interface arising from the deforming droplet during impact. After calibration of the color ratio (i.e., the fluorescence intensity ratio between two LIF dyes) against liquid temperature, 2c-PLIF measurements can be applied to both static and dynamic droplets (**Extended Data Fig. 1c**, **Supplementary Fig. 25**). PIV calculations and analyses were implemented in Davis 10 (LaVision) software. The uncertainty in the temperature field measurements was ±1.7 ℃. The relative uncertainty in velocity field measurements was <10% for more than 72% of the velocity vectors, <20% for more than 87% of the velocity vectors.

Droplets with initial diameter $D_0$ were generated using stainless steel needles and a syringe pump (Havard Pump 11 Elite). A water-cooled coil was set around the needle to control the initial droplet temperature $T_{d,0}$. The impact velocity $U_0$ was controlled by the distance between the needle and the surface. A polished silicon substrate (0.5 mm thick) sequentially rinsed with acetone, isopropanol, ethanol, and deionized water was used as the heated surface for droplet impingement. The test surface was placed on the top of a sapphire disk (thickness of 5 mm) and a ceramic heater. The surface temperature $T_w$ was measured with a K-type thermocouple. Each group of experiments was repeated 3–5 times. More details can be found in our previous work[37].

## Measurements of bottom boiling patterns

The boiling patterns at the bottom of the droplets were observed with a synchronized high-speed camera (Photron Mini AX100), following the single-wavelength RI principle. Coaxial blue LED light with a wavelength of 450 nm was used to illuminate the bottom of the droplet. The wavelength was chosen to avoid conflicts with the absorption and emission spectra of the three fluorescence dyes. An optical bandpass filter was placed in front of the microscopic lens and camera. The spatial resolution of RI was 5 μm/pixel. Because the measurements of RI required a transparent substrate, only the sapphire disk followed by the same rinsing procedure was chosen as the test surface. The RI images were processed with background subtraction. As shown in **Extended Data Figs. 2–3 and Supplementary Fig. 2**, the differences among contact boiling, unstable vapor film, and stable vapor film could be clearly discovered. The partially contact boiling pattern is shown with a dark region because the wetted area had lower reflectivity. When the droplets reach the Leidenfrost regime, reflected light from the sapphire surface and droplet liquid–air interface interferes, producing Newton’s ring patterns.

## Measurements of surface heat flux at the droplet impact point

A thin-film platinum resistor was deposited at the center of the front surface of the silicon directly beneath the droplet impact location. The Pt resistor was excited with a constant current $I = 0.01$ A (NI PXIe-2527), and the voltage $V(t)$ across it was sampled at 50 kHz (NI PXIe-6345) to resolve the transient heat-transfer dynamics between the droplet and the surface. The sensor was fabricated by standard MEMS processes: a 300 nm $SiO_2$ layer was first grown on the silicon by thermal oxidation, followed by sputter deposition of a 20 nm Cr adhesion layer and a 200 nm Pt film; the sensing area measured 300 μm × 500 μm. The time-resolved resistance of the Pt sensor, $R_{Pt}(t) = V(t)/I$, was converted to temperature through a calibrated quadratic relation, $R_{Pt} = a + b \cdot T_{Pt} + c \cdot T_{Pt}^2$. The temperature signal was then supplied as the input to an inverse heat conduction problem (IHCP; **Supplementary Note 6**) formulated for a finite-thickness plate, yielding the transient surface heat flux curve $q_c(t)$, from which the mean and peak heat flux over the single-impact analysis window (12.5 ms) were evaluated.

## Preparation of test fluids

The test fluid used for single-component droplets included deionized water, ethyl alcohol (99.8% ethanol), ethylene glycol (99.7% glycol), and isopropyl alcohol (99.7% isopropanol). Binary component droplets, including an ethanol–water mixture (0.05/0.95 vol%/vol%, 0.25/0.75 vol%/vol%, 0.5/0.5 vol%/vol%) and a glycol–water mixture (0.5/0.5 vol%/vol%, 0.75/0.25 vol%/vol%), were sufficiently mixed together with three fluorescence dyes. As different test liquids have different physical properties (i.e., viscosity and surface tension; the calculations of the temperature-dependent physical properties of the test fluids are described in detail in **Supplementary Note 7**), different types of needles with specified diameters were chosen to generate droplets with appropriate diameters.

Deionized water was carbonated by pressurizing gaseous carbon dioxide into water under constant pressure following the procedure of Panchanathan et al.[46] The concentration of $CO_2$ dissolved in water was measured by a pH meter (Mettler Toledo FE28-Standard) and calculated as $C_0 = 10^{-2 \cdot \mathrm{pH}}/K_{a1}$, where $K_{a1} = 4.33 \times 10^{-7}$ represents the first dissociation constant of carbonic acid. In our experiments, the carbonated water concentration $C_0 = 50.5$ mmol/L (pH = 3.83) with a pressurizing $CO_2$ bulk pressure of approximately 4 bar. After pressurization, the carbonated water bubbled for several seconds before stabilizing. pH measurements and droplet impingement experiments were then conducted after visible bubbling had ceased to minimize the influence of bubbles in the liquid. Fluorescence dyes were added to carbonated water with gentle mixing to minimize $CO_2$ loss.

## Data availability

The data supporting the findings of this study are available in the article and its supplementary materials. Source data are provided with this paper.

## Acknowledgments

This work was supported by the National Natural Science Foundation of China (no. 52488101, no. 52225603, and no. U2141250) and the New Cornerstone Science Foundation through the XPLORER PRIZE.

## Author contributions

R.X., P.J., and X.Z. conceived and designed the research. X.Z. and G.W. developed the physical field measurement system. X.Z. and H.L. designed the surface heat flux measurements. X.Z. performed the experiments. X.Z., R.X., H.L., F.M., and P.J. analyzed the data and discussed the results. R.X. and P.J. supervised the research. X.Z., R.X. and P.J. wrote the paper. All of the authors commented on the paper and agreed on the final version.

## Competing interests

The authors declare that they have no competing interests.

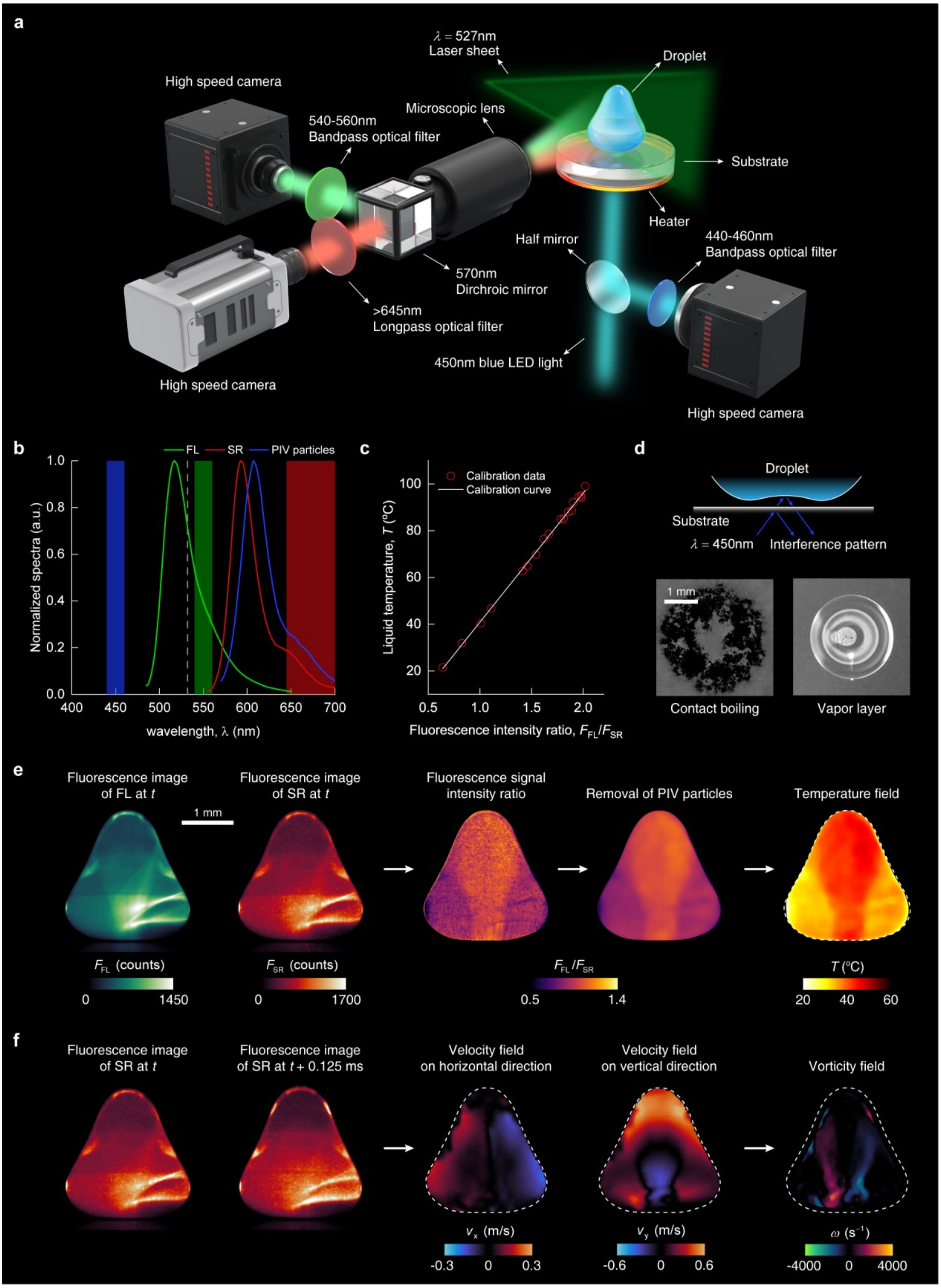

**Extended Data Fig. 1 | Experimental methods. a,** Schematic of the experimental setup. Three synchronized high-speed cameras record the fluorescence signals of distinct dyes and bottom view vapor layer dynamics. **b,** Emission spectra of the fluorescent dyes. The vertical bands denote the transmission bandwidths of each optical filter. **c,** Calibration curve relating the fluorescence intensity ratio to the liquid temperature (in water). **d,** Principle of reflection interference (RI). Representative RI images distinguish the distinct bottom view patterns of contact boiling versus the stable vapor layer. **e,** Postprocessing workflow for the temperature field. **f,** Postprocessing workflow for the velocity and vorticity fields. For detailed experimental methods, see ref.[37].

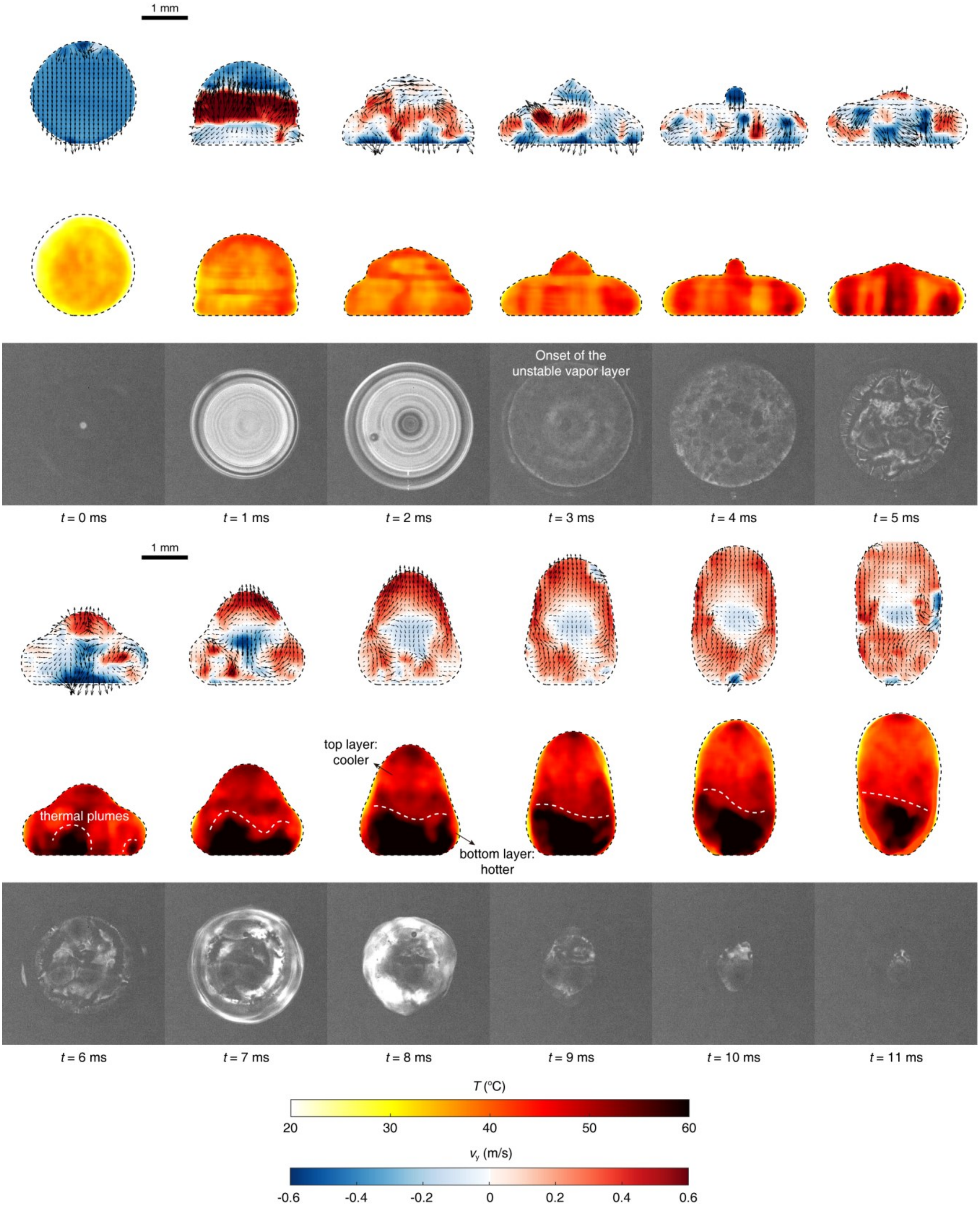

**Extended Data Fig. 2 | Simultaneous velocity fields, temperature fields, and bottom view imaging of Leidenfrost droplets in the hot-bottom state.** The parameters of water droplet impact are as follows: initial diameter $D_0$ = 2.23 mm, impact velocity $U_0$ = 0.34 m/s, and surface temperature $T_w$ = 450 ℃.

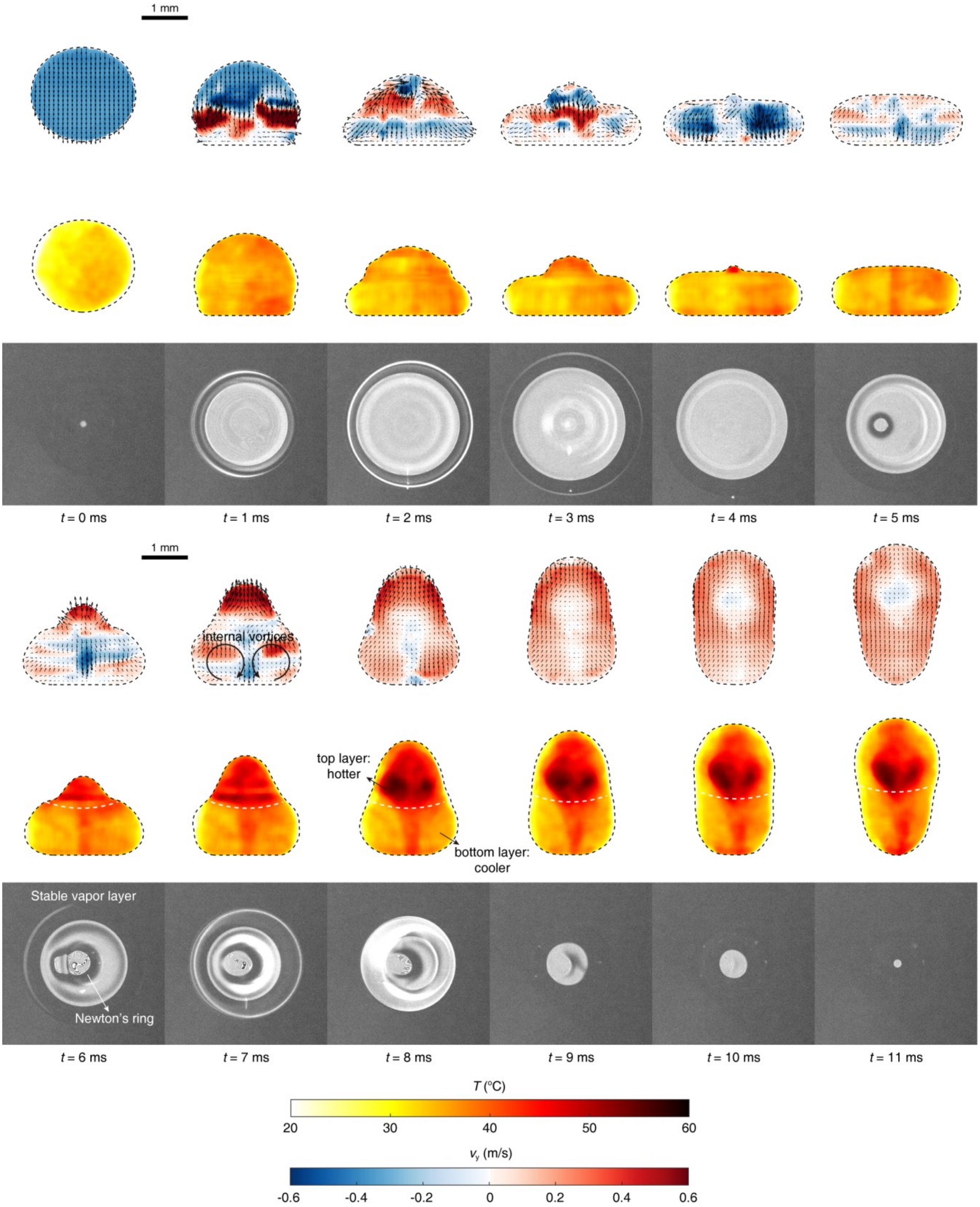

**Extended Data Fig. 3 | Simultaneous velocity fields, temperature fields, and bottom view imaging of Leidenfrost droplets in the hot-top state.** The parameters of water droplet impact are as follows: initial diameter $D_0$ = 2.23 mm, impact velocity $U_0$ = 0.34 m/s, and surface temperature $T_w$ = 590 ℃.

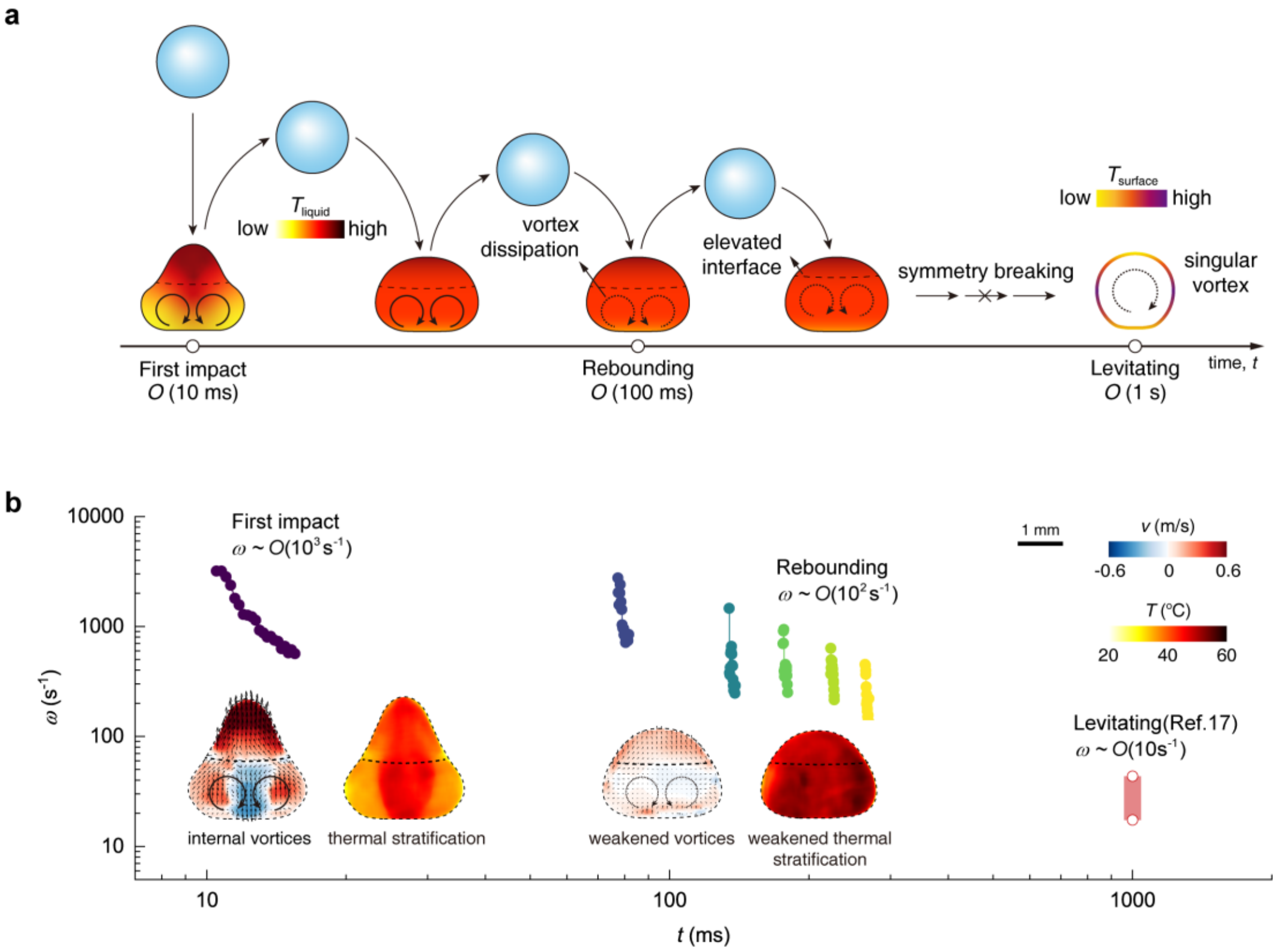

**Extended Data Fig. 4 | Continuous rebounding of Leidenfrost droplets.** **a,** Schematic of the evolution of continuous rebounding and levitating of a Leidenfrost droplet on the heated surface. Surface temperature distribution and internal flow structure of a levitating droplet, as presented for the $R$ = 1.15 mm case by Bouillant et al.[17]. Transition from a vortex pair during the first-impact and rebounding stages to a single vortex in the levitating state, accompanied by symmetry breaking. **b,** Dynamic evolution of the internal vorticity during successive rebounds. The droplet maintains a double-layer stratified structure during the first six impacts. Insets show the velocity and temperature fields at the first impact and fourth rebound (fluid: water, $D_0$ = 2.23 mm, $U_0$ = 0.41 m/s, and $T_w$ = 590 °C). The vorticity of the levitating droplet is estimated from Bouillant et al.[17] as $\omega \sim u/R$ = 17.4–43.5 $s^{-1}$, using $u$ = 2–5 cm/s and $R$ = 1.15 mm.

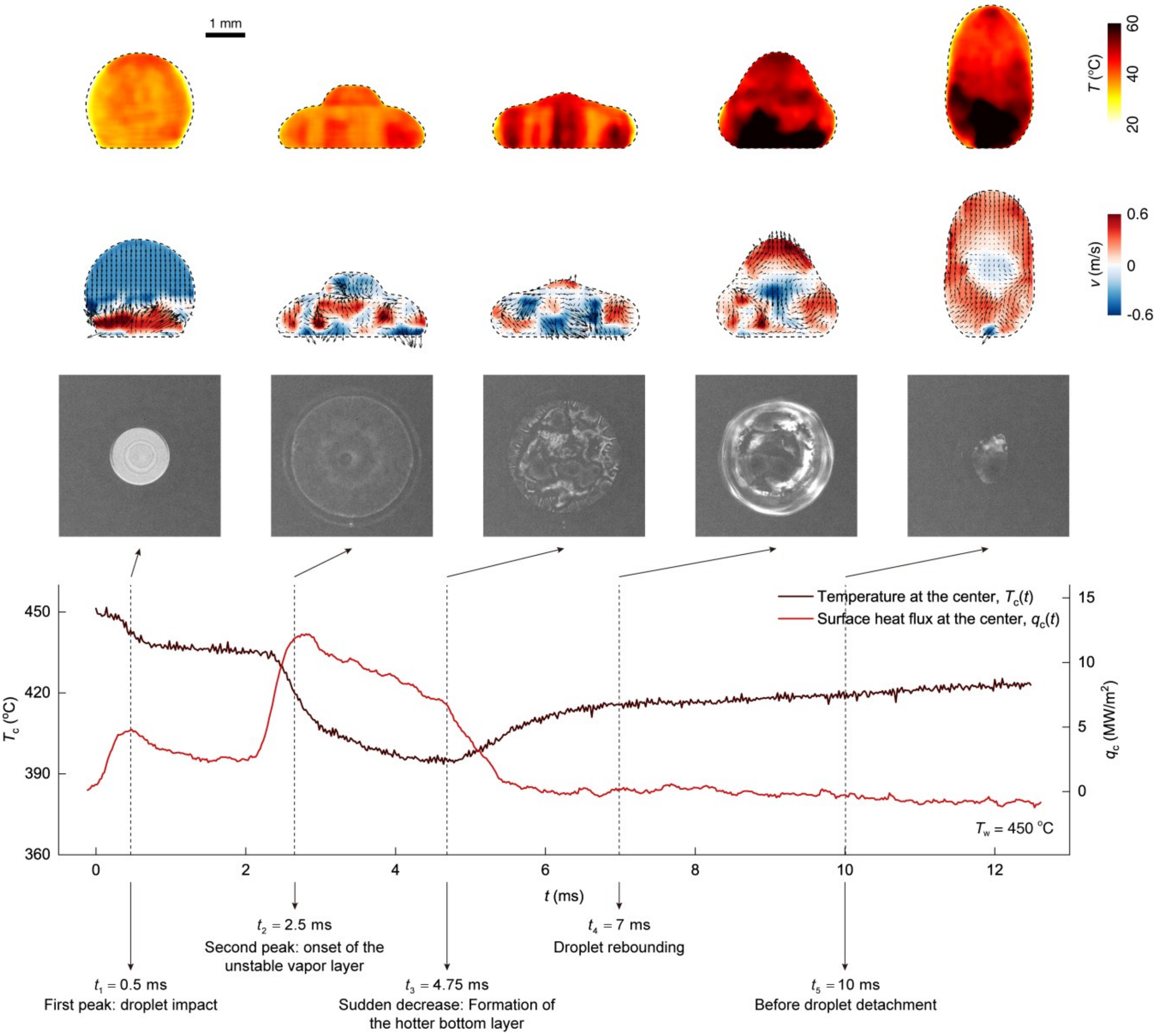

**Extended Data Fig. 5 | Transient surface temperature and heat flux at the impact point for a droplet in the hot-bottom state.** The curves show the time-resolved surface temperature and heat flux at the droplet impact point for a droplet in the hot-bottom state (fluid: water, $D_0$ = 2.23 mm, $U_0$ = 0.46 m/s, and $T_w$ = 450 °C). Velocity fields, temperature fields, and bottom view images at the indicated time steps are shown, illustrating how the hotter fluid in the bottom layer impedes heat transfer.

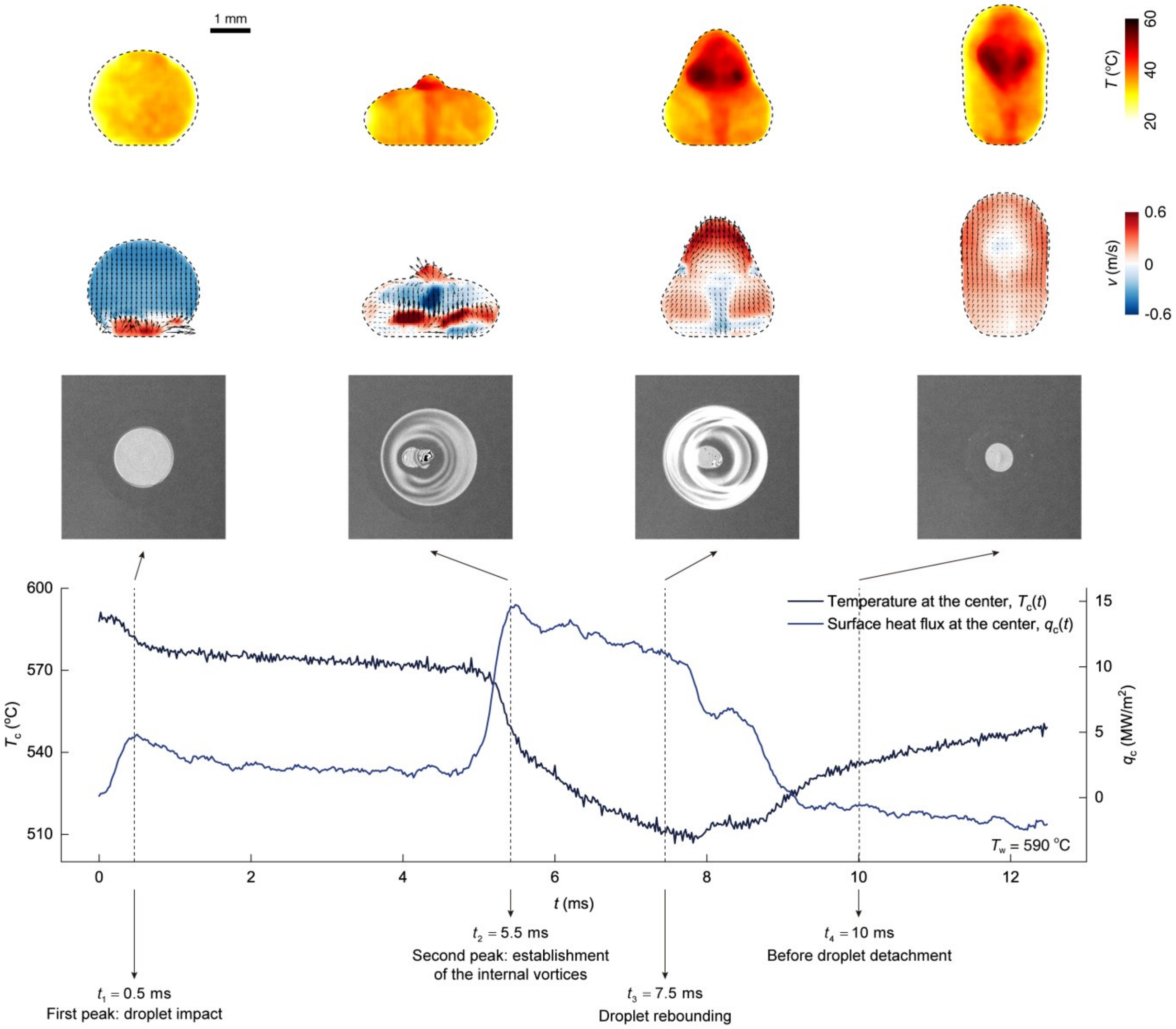

**Extended Data Fig. 6 | Transient surface temperature and heat flux at the impact point for a droplet in the hot-top state.** The curves show the time-resolved surface temperature and heat flux at the droplet impact point for a droplet in the hot-top state (fluid: water, $D_0$ = 2.23 mm, $U_0$ = 0.46 m/s, and $T_w$ = 590 °C). Velocity fields, temperature fields, and bottom view images at the indicated time steps are shown, illustrating how internal vortices transport superheated fluid out of the thermal boundary layer (TBL), thereby restoring heat transfer.

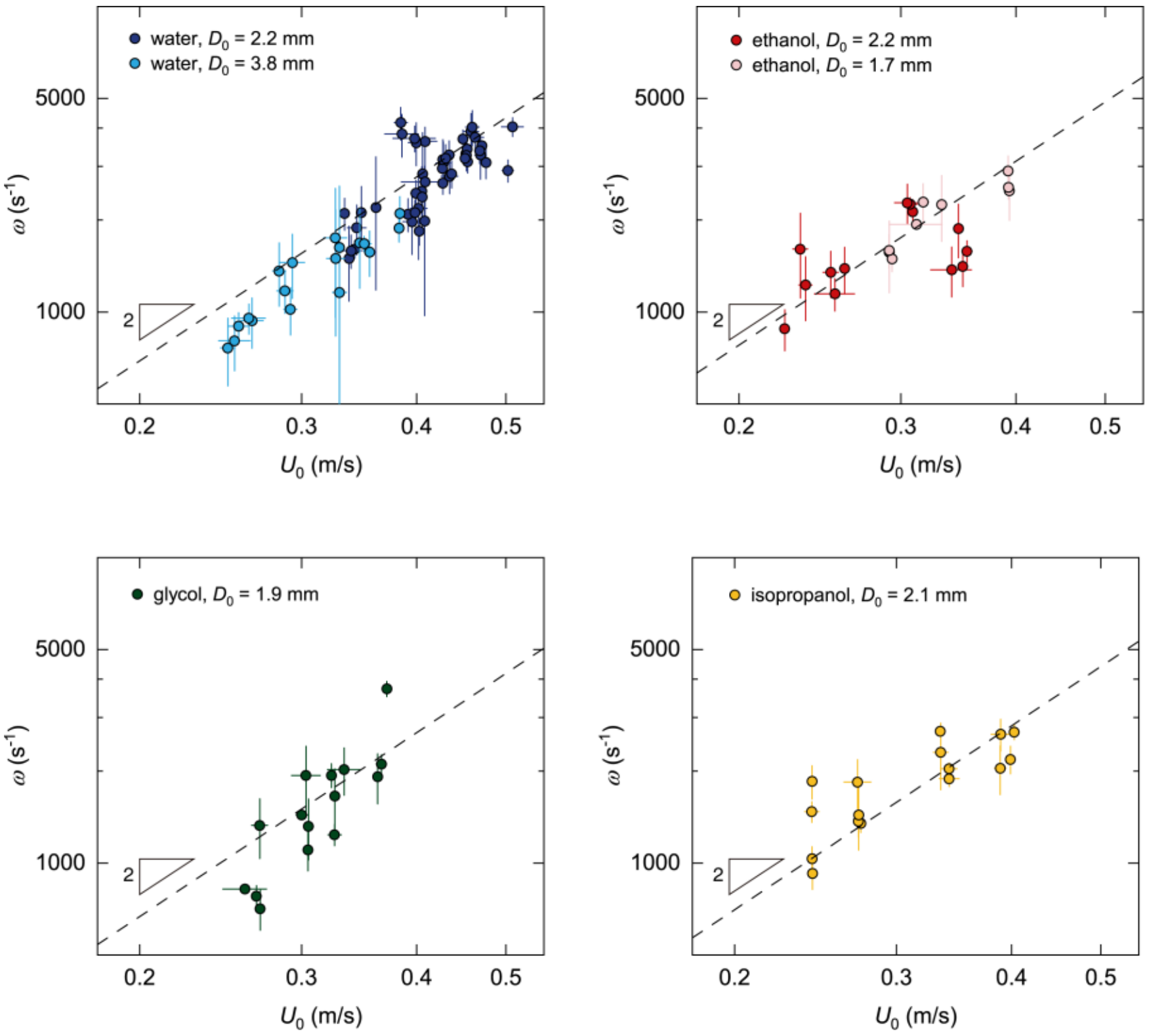

**Extended Data Fig. 7 | Relationship between vorticity in the bottom layer $\omega$ and impact velocity $U_0$ for Leidenfrost droplets in the hot-top state for pure fluids.** The panels display the velocity fields of droplets at various $U_0$ for all four pure fluids (water, ethanol, isopropanol, and ethylene glycol). The black dashed lines denote the theoretical scaling correlations $\omega \propto U_0^2$ in **Eq. (4).**

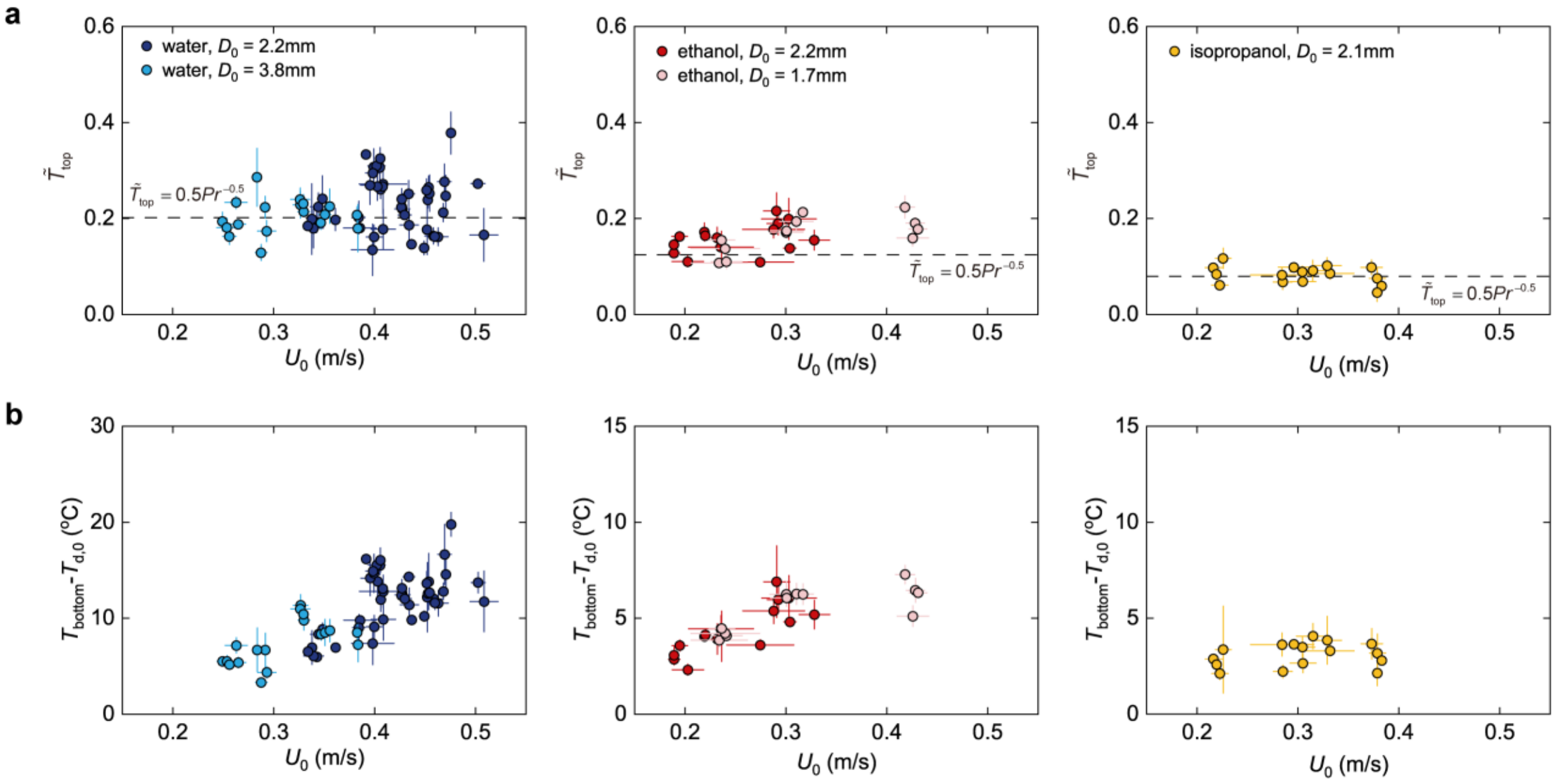

**Extended Data Fig. 8 | Top- and bottom-layer temperatures of Leidenfrost droplets for pure fluids. a,** Relationships between droplet impact velocity and dimensionless top-layer temperature for different pure fluids (water, ethanol, and isopropanol). The black dashed lines denote the theoretical relationship of $\tilde{T}_{top} \sim Pr^{-0.5}$ with a pre-factor of 0.5. **b,** Relationship between droplet impact velocity and the difference between bottom-layer and initial temperatures.

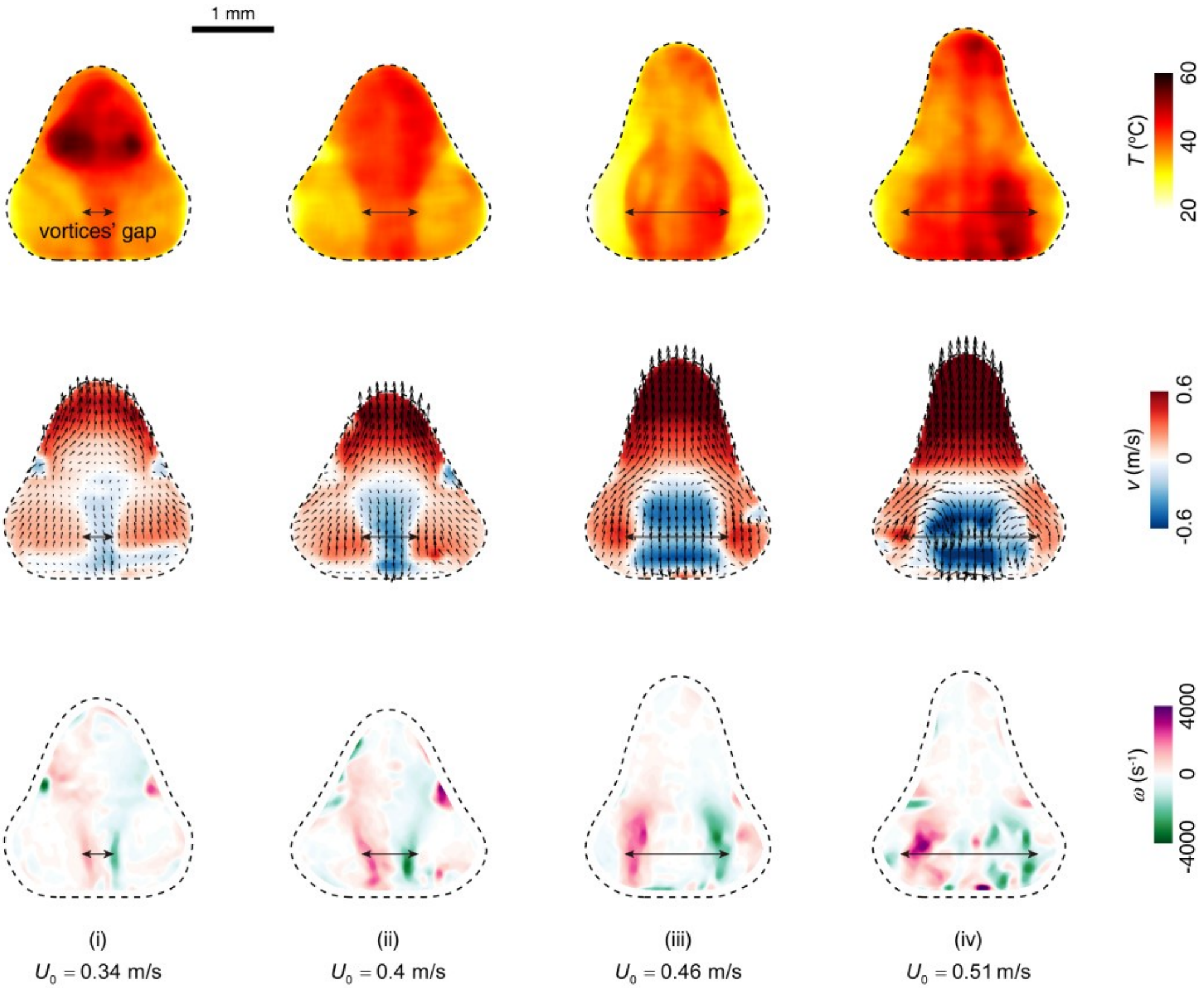

**Extended Data Fig. 9 | Dependence of the vortex gap on impact velocity $U_0$ for Leidenfrost droplets in the hot-top state.** The panels display the velocity, temperature, and vorticity fields of water droplets at various $U_0$. The surface temperature $T_w$ is 590 °C The black arrows denote the spatial distance between the vortex centers within each droplet.

**Extended Data Table 1. Summary of timescales inside Leidenfrost droplets**

| Timescale | Description | Equation | Range of key parameters | Range of timescale | Average timescale |
| --- | --- | --- | --- | --- | --- |
| $\boldsymbol{\tau}_{\mathbf{TBL}}$ | Timescale of the formation of the TBL | **Eq. (S1)** | $T_{\mathrm{w}}$ = 400–600 ℃ | 7.5–20.8 μs | 14.2 μs |
| $\boldsymbol{\tau}_{\mathbf{vort}}$ | Timescale of internal vortices | **Eq. (S2)** | $\omega$ = 1000–5000 $s^{-1}$ | 0.2–1 ms | 0.6 ms |
| $\boldsymbol{\tau}_{\mathbf{adv}}$ | Timescale of recoiling-induced advection | **Eq.(S3)** | $v_{\mathrm{top}}$ = 0.3–0.7 m/s | 3.2–7.4 ms | 5.3 ms |
| $\boldsymbol{\tau}_{\mathbf{drop}}$ | Droplet contact timescale | **Eq. (S4)** | **-** | **-** | 9.7 ms |
| $\boldsymbol{\tau}_{\mathbf{buoy}}$ | Inertial–buoyancy timescale | **Eq. (S5)** | $\Delta T$ = 10–20 ℃ | 210–297 ms | 254 ms |